\documentclass[aps,pre,twocolumn]{revtex4-2}
\usepackage{amsfonts,amssymb,amsmath,bm}
\usepackage{graphicx}
\usepackage{color}

\begin{document}

\title{Influence of polymers on coherent vortices in $2d$ turbulence}

\author{G. A. Costanzo$^1$, I. V. Kolokolov$^{1,2}$, and V. V. Lebedev$^{1,2}$ \\
$^1$ NRU Higher School of Economics, \\
101000, Myasnitskaya 20, Moscow, Russia; \\
$^2$ Landau Institute for Theoretical Physics, RAS, \\
142432, Chernogolovka, Semenova 1A, Moscow region, Russia.}

\begin{abstract}

We investigate theoretically the influence of polymers on the profile of a coherent vortex generated by the inverse cascade in two-dimensional turbulence. Using analytical calculations, we determine the first contribution to the polymer stress tensor below the coil-stretch transition within the coherent vortex. This contribution leads to an additional damping of the coherent vortex. We demonstrate that for two different cases of domination, either bottom friction or viscosity, the damping grows towards the center of the vortex, suppressing the coherent velocity in the central part of the vortex.

\end{abstract}

\date{\today}

\maketitle

\section{Introduction}

Turbulence is a chaotic state of a fluid caused by strong nonlinear hydrodynamic interaction \cite{MoYa}. This state can be caused by an external force, or it can occur without any external influence due to a strong initial flow. The latter type is called decaying turbulence, while the former is known as forced turbulence. While decaying turbulence shares some similarities with forced turbulence, it also has distinct characteristics that are beyond the scope of this paper. We will focus on the former type in this study. In our analysis, the external force may be either static or a chaotic function of time. In the latter case, we assume that the force has stationary statistical properties.

We consider turbulent states of thin fluid films, characterized by intense chaotic motions of the fluid on scales larger than the film thickness. These motions can be considered as two-dimensional flows governed by hydrodynamic equations \cite{BE12}. Other examples of systems where two-dimensional hydrodynamic flows can occur include suspended soap films and smectic films \cite{kellay2002two,Yablonskii2017}. A notable example of a two-dimensional subsystem within a three-dimensional fluid is that of a fast-rotating fluid \cite{Proudman, Pedlovsky,Ogorodnikov20}. The turbulent states observed in these cases differ significantly from those of three-dimensional turbulence.

Already, the first theoretical works on two-dimensional turbulence \cite{67Kra, 68Lei, 69Bat} revealed its fundamental difference from three-dimensional turbulence. From a theoretical perspective, this difference is due to the existence of two positive quadratic physical quantities, energy and enstrophy, that are conserved by the two-dimensional Euler equation. This leads to the formation of two distinct cascades resulting from nonlinear interactions: enstrophy flows from the forcing scale to smaller scales (direct cascade), while energy flows to larger scales (inverse cascade). Enstrophy dissipates due to viscosity at scales below the forcing length, and energy dissipates due to bottom friction at scales above the forcing length.

Statistical properties of the velocity fluctuations in the inverse cascade were investigated both experimentally \cite{Tabeling02} and numerically \cite{BCV}. Results of the works are in a good agreement with the analytical theory developed for an unbounded system \cite{KraM}. Amazingly, the normal Kolmogorov scaling is observed in the inverse cascade \cite{BCV}. The normal scaling in $2d$ is in contrast with the anomalous scaling observed in three-dimensional turbulence \cite{Frisch}. The direct (enstrophy) cascade is characterized by its own scaling laws \cite{71Kra,94FL}.

For a three-dimensional flow, the only mechanism of dissipation of kinetic energy is viscosity. Therefore, there is only one dimensionless parameter, the Reynolds number, that characterizes the degree of nonlinearity for an incompressible flow. However, when considering two-dimensional flows, such as thin fluid films, two dissipative mechanisms come into play: viscosity and bottom friction. While bottom friction can be reduced to the same effect as viscosity, it acts on scales of the order of the film thickness, so it must be taken into account separately in two-dimensional analyses of the flow.

The traditional way to produce flow in $2d$ hydrodynamics is applying to the fluid an external periodic in space static force (Kolmogorov force). Such setup was used both in laboratory experiments with thin liquid films \cite{Sommeria86,Tabeling02,Shats09,Orlov17} and in numerical simulations \cite{MCH04,Mishra15,DFKL22}. Then the transition to turbulence appears to be complicated, it could be soft transition or jump (depending on the ratio between the pumping length and the box size) and could go through some intermediate stages. Another possibility, realized in a set of numerical simulations, is the random force short correlated in time \cite{BCV,Bof07,Laurie2014,frishman17,Parfenyev2022,Xu24}.

For an intensive pumping, the inverse energy cascade leads to the accumulation of energy at the box size. The accumulation can result in the formation of coherent vortices with a size comparable to that of the box. These vortices have a well-defined mean velocity profile, which is isotropic. It is demonstrated first in the work \cite{Laurie2014}, where the model of short-correlated in time pumping forcing was numerically examined. It was found there that the velocity profile is flat, meaning that the absolute value of the velocity is independent of the distance from the center of the vortex. Further the property was confirmed numerically \cite{Parfenyev2022} and experimentally \cite{Orlov17} and some theoretical argument in favor of the flat profile were formulated \cite{KL15,kolokolov2016structure,kolokolov2016velocity,KL17}. Conditions needed for appearing the coherent vortices are discussed in Ref. \cite{DFKL22}.

In this paper, we theoretically investigate $2d$ turbulence in dilute polymer solutions. Unlike Newtonian fluids, these solutions have additional macroscopic degrees of freedom due to the elasticity of polymer molecules. The relaxation times of elastic stresses can be comparable to the time scales of flow, which means that the relationship between stress and velocity gradient is non-local in time and space.

A striking property of these solutions is that small amounts of polymer can significantly affect the flow. One well-known example is the drag reduction phenomenon, where the addition of long-chain polymers at low concentrations can reduce the drag force required to move a turbulent fluid through a tube, see Refs. \cite{Virk75,Comb90,Gyr95,Sree00}. Another example is the elastic turbulence, see Refs. \cite{GS00,GS01a,GS01b,Steinberg}, which is a chaotic flow, excited in the dilute polymer solutions at low Reynolds numbers.

The reason why small amounts of polymer can significantly modify properties of the fluid is flexibility of polymer molecules. At equilibrium a polymer molecule coils up into a spongy ball of a radius $R_0$ which is called the gyration radius. The value of $R_0$ depends on the number of monomers in the molecule, which is usually very large. For a dilute solution with the concentration of the molecules, $n$, satisfying $nR_0^3\ll1$, an influence of equilibrium size molecules on the hydrodynamic properties of the fluid can be neglected. When placed in an inhomogeneous flow, such a molecule is deformed into an elongated tangle, which can be characterized by the end-to-end vector $\bm R$. If the number of monomers in a typical polymer molecule is large, the elongation $R$ can be much larger than $R_0$. Then an influence of the molecules on the flow increases with their elongation and may become substantial.

The deformation of a polymer molecule is influenced by two factors: stretching due to velocity gradients and relaxation caused by the elasticity of the molecule. As the flow velocity (more precisely, its gradient) increases, there is a sudden transition from a coiled to an extended state for polymers, known as the ``coil-stretch transition". After this transition, the polymers begin to significantly influence the flow, leading to phenomena such as the drag reduction and the elastic turbulence\cite{Lum72,Lum73,BFL00,BFL01,FL03}.

In this paper, we investigate $2d$ weak polymer solutions. The weakness of the solution allows us to treat polymer molecules as if they were independent. We are interested in the influence of the polymer molecules on the coherent vortices generated by the inverse cascade in two-dimensional turbulence. The velocity profile of the coherent vortex in two-dimensional turbulence in the presence of the bottom friction was established in Refs. \cite{KL15,kolokolov2016structure,kolokolov2016velocity,KL17,Frishman18}. The results are outlined in Ref. \cite{KL24}.

The main focus of the studies is on calculating the non-diagonal component of the stress tensor at the top of a coherent flow. When polymers are present, there is an additional contribution to the stress tensor, which means that the velocity profile of a polymer solution must be modified compared to that of a pure fluid. The aim of this work is to examine character of these modifications. Given that we are interested in the qualitative aspects of this effect, we consider the case below the coil-stretch transition, where the effect is relatively weak.

The structure of our paper is as follows. In Section \ref{sec:polflow}, we introduce equations that describe deformations of polymers in an external flow, including both a regular and a random components. In Section \ref{sec:polmoments}, we calculate the second moments of the polymer elongation vector under such flow conditions. In Section \ref{sec:hydrodyn} we examine the back reaction of the polymers on the flow. In Section \ref{sec:conclusion} we outline our results and discuss future perspectives. In Appendix \ref{sec:shortD} we present the direct derivation of the key parameter of the theory in the framework of the model where the pumping force is short correlated in time.

\section{Polymers in a flow}
\label{sec:polflow}

A flow of a fluid is characterized by its velocity field $\bm v$ varying in space and time. We consider the incompressible flow where $\nabla \bm v=0$. The incompressibility occurs at low Mach numbers, where the velocity is much lower than the speed of sound. Then the mass density $\rho$ can be regarded to be homogeneous in space and time. We examine weak polymer solutions. The polymer density $n$ of such solutions is assumed to be homogeneous in space and time as well.

In an inhomogeneous flow, polymers are transported by the flow moving along Lagrangian trajectories. They are also deformed due to the inhomogeneities in the flow. These deformations can be described by the end-to-end vector of a polymer, which we refer to as the elongation vector. This vector is related to the elongation of the polymer tangle, and its changes can lead to changes in the entropy of the polymer. When the polymer becomes more elongated, its entropy decreases, and forces arise that try to reduce this elongation.

For relatively small deformations, the dynamics of the elongation vector $\bm R$ of a given polymer molecule can be described by the following equation
\begin{equation}
\frac{d \bm R}{d t}=(\bm R\nabla) \bm v -\gamma \bm R +\bm\zeta,
\label{bas1}
\end{equation}
where $\bm v$ is the velocity of the fluid, $\gamma$ is the relaxation decrement of the polymer, and $\bm\zeta$ is the Langevin force (thermal noise). The derivative $d/dt$ in Eq. (\ref{bas1}) represents the time derivative along a Lagrangian trajectory, and the gradient of the velocity in Eq. (\ref{bas1}) is evaluated at the position of the polymer molecule.

To establish the correlation function of the Langevin force, we introduce the elastic energy of a polymer $\mathcal {F}(R)$. For linear elasticity the energy is quadratic,
\begin{equation}
\mathcal {F}=\frac{1}{2} A R^2,
\label{bas2}
\end{equation}
where $A$ is a constant. In the thermal equilibrium and for $\bm v=0$ the PDF of $R$ is proportional to $\exp(-\mathcal {F}/T)$, where $T$ is temperature. That corresponds to the following pair correlation function of the Langevin force
\begin{equation}
\langle \zeta_i(t_1) \zeta_j(t_2)\rangle
=2\frac{\gamma T}{A}\delta_{ij} \delta(t_1-t_2).
\label{bas3}
\end{equation}
Note that we assume that the temperature $T$ is measured in energy units.

We are interested in the influence of a random velocity field $\bm v$ on the elongation vector $\bm R$. To examine the influence, one temporarily omits in Eq. (\ref{bas1}) the terms with $\gamma$ and $\bm\zeta$. Then it is reduced to
\begin{eqnarray}
\frac{d R_i}{dt}
=\sigma_{ik}R_k,
\label{psol9}
\end{eqnarray}
where $\sigma_{ik}\equiv \partial_k v_i$. The equation (\ref{psol9}) can be considered as the ordinary differential equation describing an evolution of $\bm R$ along a Lagrangian trajectory, where $\sigma_{ik}(t)$ is taken along this Lagrangian trajectory as well. The formal solution of the equation (\ref{psol9}) can be written as
\begin{equation}
R_i(t) = W_{ik}(t) R_k(0).
\label{psol10}
\end{equation}
Here the matrix $W_{ik}$ is the chronologically ordered exponent
\begin{equation}
\hat W =\mathrm{T} \exp\left[\int_0^t d\tau\, \hat\sigma(\tau)\right],
\label{psol11}
\end{equation}
where $\hat W$, $\hat\sigma$ designate the corresponding matrices. Note that $\mathrm{det}\, \hat W=1$ thanks to $\mathrm{tr}\, \hat\sigma=0$, the relation is a consequence of the incompressibility condition $\nabla\bm v=0$.

In accordance with Eq. (\ref{psol10}), the analysis of the temporal behavior of $\bm R$ is reduced to examining the eigen values $W_\pm$ of the matrix $\hat W$. Since $\mathrm{det}\, \hat W=1$, the eigen values are related as $W_+ W_-=1$. We are interested in the eigen value $W_+$ which has larger absolute value which is responsible for a growth of $\bm R$. Assuming that statistical properties of $\hat\sigma$ are independent of $\bm R$ we conclude that $W_+=\exp(\lambda t)$ where $\lambda$ is the Lyapunov exponent of the flow. The law is realized for times much larger than the correlation time of the velocity \cite{Osel,Ruelle}.

Now we restore the relaxational factor $\exp(-\gamma t)$ and conclude that for large $t$ the elongation vector behaves as $\bm R \propto \exp[(\lambda-\gamma)t]$. Therefore if $\gamma>\lambda$ then the elongation $\bm R$ relaxes. In the case it is supported only by the Langevin force $\bm\zeta$. If $\lambda>\gamma$ then the elongation vector $\bm R$ is increased without a restriction. It means that the polymers pass into the non-linear regime or the back reaction of the polymers to the flow becomes relevant. Both effects stop the increase of the elongation vector $\bm R$.

There is a special case of a static shear flow. In this case the elongation $\bm R$ increases without a restriction if $\gamma=0$. However, the increase is characterized by a power function of time. Therefore the increase is suppressed by the relaxation term with any non-zero $\gamma$. Again, in this case $\bm R$ is supported only by the Langevin force $\bm\zeta$.

\section{Moments of the elongation vector}
\label{sec:polmoments}

Further we examine polymers inside a coherent vortex. The velocity of the vortex consists of the coherent part and fluctuations near the coherent velocity. The coherent velocity of the vortex is the differential rotation, which can be characterized by the azimuthal velocity $U(r)$ where $r$ is the distance between the observation point and the center of the vortex. Locally, the differential rotation is a shear flow. The shear rate $\Sigma$ of the flow is defined as
\begin{equation}
\Sigma=r\partial_r(U/r).
\label{shear}
\end{equation}
Note that the quantity is zero for a solid body rotation where $U\propto r$.

The profile $U(r)$ varies depending on the specific situation. If the bottom friction is significant, one deals with a flat velocity profile where $U$ is independent of $r$, see Refs. \cite{Laurie2014,KL15,kolokolov2016structure,kolokolov2016velocity,KL17}. Then $U$ can be estimated as
\begin{equation}
U\sim (\epsilon /\alpha)^{1/2},
\label{with5}
\end{equation}
where $\epsilon$ is the power of the pumping force per unit mass and $\alpha$ is the bottom friction coefficient. For the case the local shear rate $\Sigma$ is $\Sigma=-U/r$, in accordance with Eq. (\ref{shear}). The flat velocity profile is realized provided $r\gg l_f$ where $l_f$ is the correlation length of the pumping force and $r\gg (\nu/\alpha)^{1/2}$ where $\nu$ is the kinematic viscosity coefficient.

If the bottom friction is negligible then another profile of $U$ is realized \cite{DFKL22}. In this case the shear rate $\Sigma$ is estimated as $\Sigma\sim (\epsilon/\nu)^{1/2}$. If $\epsilon$ is independent of $r$ then $\Sigma$ is independent of $r$ as well and the velocity profile $U$ is expressed as
\begin{equation}
U=-\Sigma r \ln(r_v/r),
\label{logpr}
\end{equation}
where $r_v$ has the meaning of the vortex radius. Again, the approximation implies $r\gg l_f$. Note also that inside the vortex where $r<r_v$ the velocity $U$ and the shear rate $\Sigma$ have opposite signs.

Now we take into account both the coherent and fluctuating components of the velocity in Eq. (\ref{bas1}). We assume that the coherent velocity inside the vortex is stronger than the velocity fluctuations. Then the only relevant component of the gradient of the fluctuation velocity is $\varsigma=r^{-1}\partial_\varphi v_r$ figuring in Eq. (\ref{with6}), see Refs. \cite{CKLT05, Tur07}. Keeping the only component $\varsigma$ we reduce Eq. (\ref{with6}) to the following two scalar equations for the radial and azimuthal components of the elongation vector
\begin{eqnarray}
\frac{d}{dt}R_r=-\gamma {R_r}  +\varsigma R_\varphi +\zeta_r,
\label{with6} \\
\frac{d}{dt}R_\varphi= -\gamma{R_\varphi}+\Sigma R_r +\zeta_\varphi.
\label{with7}
\end{eqnarray}
The Langevin forces $\zeta$ are still determined by Eq. (\ref{bas3}).

The reason why the only component of the fluctuating velocity gradient, $\varsigma$, is relevant is because it enters all observable quantities with the large factor $\Sigma$, see Refs. \cite{CKLT05, Tur07}. However, the role of other components of the velocity gradient increases as $r$ grows. This imposes some restrictions on the region where Eqs. (\ref{with6},\ref{with7}) can be applied. Say, for the viscous velocity profile (\ref{logpr}) the restriction is
\begin{equation}
r/l_f\ll \epsilon^{1/2} l_f^2/\nu^{3/2}=\mathrm{Re}^{3/2}.
\label{restriction}
\end{equation}
Here, $\mathrm{Re}$ is the Reynolds number at the pumping length, which should be high in the turbulent state. If the bottom friction $\alpha$ is relevant, the restriction is formulated in a more complex manner. In any case, there is room for the validity of Eqs. (\ref{with6},\ref{with7}), which are related to the inequalities that control the turbulence. 

One can neglect the non-linear interaction between the velocity fluctuations within the coherent vortex \cite{KL15,kolokolov2016structure,kolokolov2016velocity,KL17}. In this case, the fluctuations of the velocity generated by the pumping force are then carried along the Lagrangian trajectories by the coherent flow of the vortex. As we will see immediately, the correlation time of the velocity fluctuations is much smaller than the characteristic time of the dynamics of the polymer elongation. It leads to simplifications of the statistical properties of $\varsigma$.

Statistical properties of any random quantity can be characterized by its correlation function. If its correlation time is much less than the characteristic time of the processes we are interested in then the quantity is effectively delta-correlated in time, thus
\begin{equation}
\langle\varsigma(t_1) \varsigma(t_2)\rangle
=2D \delta (t_1-t_2).
\label{with8}
\end{equation}
The relation (\ref{with8}) completes the determination of the system of equations (\ref{with6},\ref{with7}).

Note that any random quantity, delta-correlated in time, possesses a normal (Gaussian) probability distribution. The reason is that it enters all observable quantities via integrals over time. The integrals are equivalent to summation of a large number of independent random variables and are, consequently, subjects of the central limit theorem. Therefore Eq. (\ref{with8}) completely characterize statistical properties of the random variable $\varsigma$.

The correlation time of velocity fluctuations depends on the character of the pumping force. If the force has a short correlation in time, then the velocity fluctuations will also short correlated. However, even in the case of a static pumping force, the fluctuation have an effectively finite correlation time, since their analysis should be conducted in the Lagrangian reference frame, attached to the vortex. The vortex (as a whole) moves with a random velocity in the laboratory reference frame. We designate the characteristic value of the velocity as $U_c$. Thus the force static in the laboratory reference frame moves in the Lagrangian frame. Therefore the correlation time $\tau$ of the pumping force can be estimated as the correlation length of the force $l_f$ divided by $U_c$, $\tau=l_f/U_c$. Since $\Sigma\sim U/r$, $U\lesssim U_c$ and the region $r\gg l_f$ is considered, we conclude $\tau \ll \Sigma^{-1}$. The inequality justifies the approximation (\ref{with8}).

We assume $\Sigma \gg D$, the inequality reflects the dominance of the coherent flow over its fluctuations within the vortex. Then the characteristic time of the polymer dynamics related to the flow is estimated as $(\Sigma^2 D)^{-1/3}$ \cite{CKLT05,Tur07}. We are interested in the case $\gamma \sim (\Sigma^2 D)^{1/3}$ corresponding to a vicinity of the coil-stretch transition. Then the characteristic rate of the polymer dynamics is estimated as $\gamma\sim(\Sigma^2 D)^{1/3}$. Note that this rate is much smaller than $\Sigma$ thanks to the inequality $\Sigma\gg D$.

After creation by the pumping force velocity fluctuations evolve. The main effect in the Lagrangian frame is a deformation of the fluctuations by the shear flow. Thus $\Sigma^{-1}$ plays the role of the correlation time of the velocity fluctuations in the Lagrangian reference frame. Therefore the quantity $D$ in Eq. (\ref{with8}) can be estimated as follows
\begin{equation}
D\sim \epsilon /(\Sigma^2 l_f^2).
\label{with1}
\end{equation}
Then the inequality $\Sigma\gg D$ implies $\Sigma^3 l_f^2\gg\epsilon$. Again, it is a manifestation of the dominance of the coherent flow over its fluctuations within the vortex. The explicit calculation of the parameter $D$ for the case of the short correlated in time pumping, presented in Appendix \ref{sec:shortD}, confirms the estimation (\ref{with1}).

One can find an estimation of the power of the external pumping for the case of a static pumping force \cite{kolokolov2016velocity}. We designate as $\bm f$ the force per unit mass. In the Lagrangian frame the force has the correlation time $\tau=l_f/U_c$. By definition, $\epsilon$ is power, that is the product of the force $f$ by the velocity $f \tau$ correlated with the force. The corresponding power is the product of
the force and of the velocity, that is $f^2 \tau$. Thus we arrive at the estimation
\begin{equation}
\epsilon \sim f^2 \tau \sim f^2 l_f/U_c.
\label{with2}
\end{equation}
Then we find
\begin{equation}
D\Sigma^2\sim f^2 /(l_f U_c),
\label{with3}
\end{equation}
as a consequence of Eq. (\ref{with1}).

After averaging over statistics of the fluctuations $\varsigma$, $\zeta_i$ in accordance with Eqs. (\ref{bas3},\ref{with8}), one finds from Eqs. (\ref{with6},\ref{with7}) the following equations for the moments of the elongation vector
\begin{eqnarray}
\frac{d}{dt}\langle R_r^2 \rangle
=2 D \langle R_\varphi^2 \rangle
-2\gamma \langle R_r^2 \rangle
+2\gamma T/A,
\label{with9} \\
\frac{d}{dt}\langle R_r R_\varphi \rangle
=\Sigma \langle R_r^2 \rangle -2 \gamma \langle R_r R_\varphi \rangle,
\label{with10} \\
\frac{d}{dt}\langle R_\varphi^2 \rangle
=2 \Sigma \langle R_r R_\varphi \rangle
-2\gamma \langle R_\varphi^2 \rangle
+2 \gamma T/A.
\label{with11}
\end{eqnarray}
A stationary solution of the equations reads
\begin{equation}
\langle R_r R_\varphi \rangle
=\frac{\Sigma \gamma (\gamma+D)}{2\gamma^3-D\Sigma^2}
\frac{T}{A}.
\label{with12}
\end{equation}
{If $\gamma \sim (\Sigma^2 D)^{1/3}$ then one can neglect $D$ in the nominator in Eq. (\ref{with12}) since it is smaller than $\gamma$.}

The solution (\ref{with12}) exists if $2\gamma^3>D\Sigma^2$. Otherwise the system of equations (\ref{with9},\ref{with10},\ref{with11}) has a solution growing as time goes. Thus the equality $2\gamma^3=D\Sigma^2$ corresponds to the coil-stretch transition. The value is in accordance with the estimations given above. Estimating the product $D\Sigma^2$ in accordance with Eqs. (\ref{with1},\ref{with3}), we conclude that the coil-stretch  transition occurs homogeneously in $r$. For the pumping short correlated in time, the quantity $\epsilon$ in Eq. (\ref{with1}) is by definition a constant, therefore $D\Sigma^2$ is a constant as well. The expression (\ref{with3}) contains the quantity $U_c$ which is $r$-independent, therefore $D\Sigma^2$ is $r$-independent as well.

\section{Dynamic equations of the polymer solution}
\label{sec:hydrodyn}

In accordance with the expression (\ref{bas2}) for the elastic energy, the polymer molecule elongated to $\bm R$ generates the pair of the forces $-A \bm R$ applied to the fluid. Multiplying the pair of the forces by $\bm R$ (the distance between their application points) we find the contribution to the stress tensor
\begin{equation}
-A R_i R_k \delta(\bm r-\bm r_p),
\label{bas4}
\end{equation}
caused by a single elongated polymer. The stress tensor (\ref{bas4}) corresponds to the polymer located at the point $\bm r_p$.

Being interested in the dynamics of the flow over distances much larger than the intermolecular spacing, it is necessary to average the contribution (\ref{bas4}) over closely spaced polymer molecules. The equations (\ref{with6},\ref{with7}) show that close polymer molecules have similar statistical properties. Therefore the averages $\langle R_i R_k \rangle$ can be treated as fields slowly varying in space. Then one finds the following contribution to the elastic stress tensor
\begin{equation}
-A n \langle R_i R_k \rangle,
\label{bas5}
\end{equation}
where $n$ is the density of the polymers.

Taking into account the elastic stress tensor (\ref{bas5}), one obtains the following generalization of the Navier-Stokes equation for the polymer solution
\begin{eqnarray}
\left(\partial_t +\bm v \nabla\right) v_i=-\rho^{-1}\partial_i p +f_i
\nonumber \\
+\rho^{-1}\partial_k( n \langle A R_i R_k \rangle)
+\nu \nabla^2 v_i-\alpha v_i.
\label{psol2}
\end{eqnarray}
Here $p$ is pressure, $\rho$ is mass density, $\nu$ is kinematic viscosity coefficient, $\alpha$ is the bottom friction coefficient, and $\bm f$ is an external force per unit mass applied to the polymer solution. The force generates the turbulent flow.

For an incompressible fluid the pressure $p$ is not a dynamic variable. Taking the derivative of Eq. (\ref{psol2}) and using the incompressibility condition $\nabla \bm v=0$, one finds
\begin{equation}
\nabla^2 p=
\partial_i \partial_k \left( n \langle A R_i R_k \rangle \right)
-\rho \partial_i v_k \partial_k v_i,
\label{psol3}
\end{equation}
where we assumed that the condition $\nabla \bm f=0$ is satisfied. The relations (\ref{psol2},\ref{psol3}) can be used to find the equation for the average velocity profile after averaging over fast variables like in Ref. \cite{kolokolov2016structure}.

In accordance with Eq. (\ref{psol2}) the contribution related to the polymers to the equation for the angular component of the coherent velocity $U$ is
\begin{equation}
\rho \partial_t U \leftarrow
nA (\partial_r+2/r) \langle R_r R_\varphi \rangle.
\label{with13}
\end{equation}
Here one should substitute the expression given by Eq. (\ref{with12}) to obtain
\begin{equation}
\rho \partial_t U \leftarrow
nT \left(\partial_r+\frac{2}{r}\right)
\frac{\Sigma \gamma^2}{2\gamma^3-D\Sigma^2}.
\label{with14}
\end{equation}
Having in mind the case $\gamma\sim (D\Sigma^2)^{1/3}$ we omitted the term with $D$ in the nominator in Eq. (\ref{with12}). Note that the elastic constant $A$ drops from Eq. (\ref{with14}). This makes the expression quite universal.

For the flat velocity profile, when $\Sigma =- U/r$, one finds
\begin{eqnarray}
\rho \partial_t U \leftarrow
-\frac{nTU}{r^2}
\frac{ \gamma^2}{2\gamma^3-D\Sigma^2}.
\label{with15}
\end{eqnarray}
For the viscous velocity profile (\ref{logpr}) where $\Sigma$ is independent of $r$ one obtains
\begin{equation}
\rho \partial_t U \leftarrow
-\frac{2nTU}{r^2 \ln(r_v/r)}
\frac{ \gamma^2}{2\gamma^3-D\Sigma^2}.
\label{with16}
\end{equation}
In both cases we deal with the additional damping of the coherent flow.

Note two features of the damping described by Eqs. (\ref{with15},\ref{with16}). First, the denominators in Eqs. (\ref{with15},\ref{with16}) diminish as we approach the coil-stretch transition. Thus, the weak thermal effect is amplified in the vicinity of the transition. Second, the relative value of the terms in the right hand sides of Eqs. (\ref{with15},\ref{with16}) increases as $r$ diminishes. Thus, the region near the center of the vortex is most affected by the polymer damping.

 \section{Conclusion}
\label{sec:conclusion}

Polymers in a turbulent flow create an additional pathway for energy dissipation. Therefore one could anticipate that the velocity profile of coherent vortices in $2d$ turbulence may be reduced in the presence of polymers. We examined theoretically this effect in weak polymer solutions regarding that the polymers are below the coil-stretch transition. The final results of our calculations are presented by Eqs. (\ref{with15},\ref{with16}), obtained for the cases where the bottom friction and viscosity are dominating.

The expressions, given by  Eqs. (\ref{with15},\ref{with16}), represent the polymer contributions to the flow damping. They are quite universal being independent of the polymer elasticity and containing solely the temperature. The contributions enhance as the polymers approach the coil-stretch transition and are dependent on the distance from the center of the vortex $r$. This dependence, $\propto r^{-2}$, mens, that the central region of the vortex is mainly influenced by the polymer damping. The properties opens up the possibility of arising unusual coherent vortices in turbulent $2d$ polymer solutions.

Next, one should go away the considered simplest case and examine the case of essentially elongated polymers. This state is achieved above the coil-stretch transition. Then the back reaction from the polymers to the flow is not weak and can essentially modify the velocity profile of the coherent vortex. There are two different possibilities, depending on the mechanism stopping the elongation of the polymers above the coil-stretch transition.

The first possibility is related to the back reaction of the polymers to the flow, which modifies it in such a way that the elongation of the polymers is stopped. The possibility can be realized in spirit of the works \cite{BFL00,BFL01,FL03}. The approach enables one to stay inside the linear dynamics of the polymer molecules exploited in our current paper.

The second possibility is related to an essential non-linearity of the polymer dynamics stopping the elongation of the polymers. The possibility is realized, particularly, in the experiments with the elastic turbulence \cite{Steinberg}. In this case one should exploit some non-linear model of the polymer dynamics, say, FENE-P model \cite{Bird}. It will require a modification of the theoretical framework for both describing the dynamics of polymers and their influence on flow.

We hope to conduct the investigations that were announced in the near future.

{\acknowledgements}

IK and VL thank the Ministry of Science and Higher Education of the Russian Federation for financial support. The work was supported by the Russian Science Foundation (Project No. 23-72-30006).

\appendix

\section{Short correlated pumping}
\label{sec:shortD}

Here we consider the model of pumping short correlated in time. Then the pumping force per unit mass $\bm f$, entering Eq. (\ref{psol2}), is characterized by the pair correlation function
\begin{equation}
\langle f_i(t_1,\bm r_1) f_j(t_2,\bm r_2) \rangle
=\delta(t_1-t_2) w_{ij}(\bm r_1-\bm r_2),
\label{forceb}
\end{equation}
where we assumed that statistical properties of the pumping are homogeneous in space. Assuming that $\nabla \bm f=0$ we find in Fourier representation
\begin{equation}
w_{ij}(\bm k)
=(\delta_{ij}-k_i k_j/k^2)\chi(\bm k)/k^2,
\label{forcew}
\end{equation}
where $\chi$ determines the pair correlation function of $\phi=\mathrm{curl}\, \bm f$:
\begin{equation}
\langle \phi(t_1,\bm r_1)
\phi(t_2,\bm r_2)\rangle
=\delta(t_1-t_2) \chi(\bm r_1-\bm r_2).
\label{force1}
\end{equation}
The power of the external force per unit mass $\epsilon$ for the $\delta$-correlated force, see Eq. (\ref{forceb}), is written as
\begin{equation}
\epsilon=
\frac{1}{2}
\int \frac{d^2 k}{(2\pi)^2}w_{ii}
=\frac{1}{2}\int \frac{d^2 k}{(2\pi)^2 k^2}
\chi(\bm k) ,
\label{force2}
\end{equation}
where we used Eq. (\ref{forcew}).

We analyze the dynamics of the velocity fluctuations in the Lagrangian reference frame attached to the coherent velocity of the vortex. Our aim is to calculate the quantity $D$ entering Eq. (\ref{with8}). It can be written as
\begin{equation}
D=\int_0^\infty ds\, \langle \varsigma(t-s)\varsigma(t)\rangle,
\label{basicD}
\end{equation}
where $\varsigma$ is taken along a Lagrangian trajectory, passing through the observation point at time $t$. Then averaging in Eq. (\ref{basicD}) is averaging over time $t$. In our case, where the velocity field is determined by the azimuthal velocity $U$, the trajectories are circles with the center in the center of the vortex. Thus $D$ is a function of the circle radius $r$.

Now we return to Eq. (\ref{force2}). If the origin of the Lagrangian reference frame is located at a distance $r_0$ from the center of the vortex, then the equation for the fluctuations of the vorticity, $\varpi$, can be in the main approximation written as \cite{KL15,kolokolov2016structure,kolokolov2016velocity,KL17}:
\begin{equation}
\partial_t \varpi +\Sigma x_1 \frac{\partial}{\partial x_2}\varpi
=\phi,
\label{force3}
\end{equation}
see Refs. \cite{KL15,kolokolov2016structure,kolokolov2016velocity,KL17}. Here $x_1=r-r_0$ and $x_2$ is the coordinate in the azimuthal direction. The component of the velocity gradient $\varsigma$ entering Eq. (\ref{with6}) is expressed via $\varpi$ as
\begin{equation}
\varsigma=\frac{\partial_2^2}{\partial_1^2+\partial _2^2}\varpi,
\label{varsi}
\end{equation}
where $\partial_1,\partial_2$ are derivatives over $x_1,x_2$.

The following analysis is performed in spirit of Ref. \cite{KL24}. Passing to Fourier transform in Eq. (\ref{force3}) and solving the resulting equation by characteristics, one finds
\begin{equation}
\varpi(t,\bm k) =
\int_{0}^\infty ds\,
\phi(t-s, k_1+\Sigma s k_2,k_2).
\label{force4}
\end{equation}
Substituting Eqs. (\ref{force1},\ref{varsi}) into Eq. (\ref{basicD}), one obtains
\begin{eqnarray}
D=\int_0^\infty dt \int_0^\infty ds \int \frac{d^2k}{(2\pi)^2}
\nonumber \\
\frac{k_2^4 \chi(k_1+\Sigma k_2 t+\Sigma k_2 s, k_2)}
{(k_1^2+k_2^2)[(k_1+\Sigma k_2 t)^2+k_2^2]}.
\label{gius1}
\end{eqnarray}
One checks that the integral converges.

Introducing the variables $a=|\Sigma k_2| t$, $b=|\Sigma k_2| s$, we rewrite the expression (\ref{gius1}) as
\begin{eqnarray}
D=\frac{1}{\Sigma^2}\int_0^\infty da \int_0^\infty db
\int \frac{d^2k}{(2\pi)^2}
\nonumber \\
\frac{k_2^2}{(k_1-a-b)^2+k_2^2}
\frac{\chi(\bm k)}{(k_1-b)^2+k_2^2} ,
\label{giusnew}
\end{eqnarray}
where we changed the variable $k_1+a+b\to k_1$. Taking the integral in Eq. (\ref{giusnew}) first over $a$ and then over $b$ one obtains
\begin{eqnarray}
D=\frac{1}{2\Sigma^2}
\int \frac{d^2k}{(2\pi)^2}\chi(\bm k)
\nonumber \\
\left[\pi/2+\arctan(k_1/k_2)\right]^2
\nonumber
\end{eqnarray}
Assuming, that $\chi$ is a function of the absolute value $k$ of the wave vector and taking the integral over angles, one finds the universal expression
\begin{equation}
D=\frac{\pi^2}{6 \Sigma^2}
\int \frac{d^2k}{(2\pi)^2}\chi(k).
\label{force5}
\end{equation}
Taking into account Eq. (\ref{force2}), one finds from Eq. (\ref{force5}) the estimate (\ref{with1}) since the function $\chi$ is characterized by the correlation length $l_f$.

\end{document}